\documentclass[aip,jap,reprint,amsmath,amssymb,floatfix]{revtex4-2}
\usepackage[T1]{fontenc}
\usepackage[utf8]{inputenc}
\usepackage{graphicx}
\usepackage{xcolor}
\usepackage[hidelinks]{hyperref}
\usepackage{amsopn}
\usepackage{amssymb}

\newcommand{\hd}[2]{\begin{tabular}[b]{@{}c@{}}#1\\#2\end{tabular}}

\begin{document}

\title{From coherent to partially relaxed BaTiO$_3$ on La$_{0.7}$Sr$_{0.3}$MnO$_3$ electrodes: a thickness guide to tetragonality}

\author{Edgar Chaslin}
\email{edgar.chaslin@cea.fr}
\author{Jean-Baptiste Moussy}
\author{Anne Forget}
\author{Antoine Barbier}
\email{antoine.barbier@cea.fr}
\affiliation{Université Paris-Saclay, CEA, CNRS, Service de Physique de l'Etat Condensé (SPEC), 91191 Gif-sur-Yvette, France}

\begin{abstract}
BaTiO$_3$ (BTO) films grown on La$_{0.7}$Sr$_{0.3}$MnO$_3$ (LSMO) electrodes are the active layer of ferroelectric tunnel junctions and magnetoelectric heterostructures, and their strain state sets their tetragonality and electric polarization. The relaxation of the $-2.3\%$ misfit was followed in 5, 8 and 17~nm-thick BTO films grown by molecular beam epitaxy on LSMO/Nb:SrTiO$_3$(001), combining in situ reflection high-energy electron diffraction with ex situ high-resolution x-ray diffraction. Plastic relaxation sets in between 5 and 8~nm and then proceeds gradually, the coherent part saturating at about 9~nm. The film-averaged $c/a$ decreases from 1.060 to 1.054 and 1.039 for the 5, 8 and 17~nm films, and the relaxed part of the 17~nm film reaches 1.026. These results provide a guide for choosing the BTO thickness: up to 5~nm for strained, highly tetragonal BTO, or beyond about 10~nm for relaxed BTO with a reduced tetragonality.
\end{abstract}

\maketitle
\thispagestyle{plain}

\section{Introduction}
\label{sec:intro}

Ferroelectric BaTiO$_3$ (BTO) grown on the half-metallic manganite La$_{0.7}$Sr$_{0.3}$MnO$_3$ (LSMO) is a model system for ferroelectric tunnel junctions,\cite{Tsymbal2006,Garcia2009} ferroelectric memristors\cite{Chanthbouala2012} and the electric control of spin polarization and interface magnetism.\cite{Garcia2010,Yin2013} In these heterostructures, the BTO layer is a few nanometers thick and its polarization is coupled to strain. The compressive in-plane strain imposed by SrTiO$_3$ (STO)-based templates leads to an elongation of the $c$ axis due to the unit-cell volume conservation and enhances the out-of-plane polarization and the Curie temperature,\cite{Pertsev1998,Choi2004,Schlom2007} the tetragonality $c/a$ being a structural signature of the polarization.\cite{Lichtensteiger2005}

In BTO/LSMO//STO heterostructures, the tens-of-nanometers-thick LSMO electrode is fully strained to the STO substrate and does not relax due to the limited misfit ($+0.8\%$), so BTO experiences the in-plane lattice parameter of STO ($a_\mathrm{STO} = 3.905$~\AA). The misfit with bulk tetragonal BTO ($a_\mathrm{bulk} = 3.995$~\AA, $c_\mathrm{bulk} = 4.039$~\AA, ICDD PDF 04-013-5890) thus amounts to $-2.3\%$, and coherence is only preserved below a critical thickness $h_\mathrm{c}$, above which misfit dislocations are introduced.\cite{Matthews1974} In BTO films on STO, relaxation proceeds mainly through $a\langle100\rangle$ misfit dislocations connected to threading segments forming half-loops,\cite{Suzuki1999,Sun2004} whose strain fields can locally suppress the polarization in ferroelectric heterostructures\cite{Chu2004,Nagarajan2005} and generate strain gradients.\cite{Catalan2005} The onset of relaxation depends on the growth method and kinetics. Misfit dislocations were detected above 2--4~nm in BTO grown by molecular beam epitaxy (MBE) on STO,\cite{Sun2004} and relaxation was completed at about 10~nm in plasma-assisted MBE,\cite{Barbier2012} whereas sputtered BTO on SrRuO$_3$/STO remained fully strained up to about 30~nm.\cite{Petraru2007} However, the relationship between in situ growth-front relaxation and the resulting strain state and tetragonality of BTO films has not yet been systematically established for BTO grown on LSMO electrodes. This relationship is critical for controlling the BTO thickness to achieve targeted functionalities.

In this work, the relaxation of BTO films grown by MBE on LSMO/Nb:STO(001) was followed in situ by reflection high-energy electron diffraction (RHEED) during growth and characterized ex situ by high-resolution x-ray diffraction (XRD) for nominal thicknesses of 5, 8 and 17~nm. The in-plane parameter of the growth front, the film-averaged lattice parameters, the distribution of local strain states and the thickness of the coherent part were compared in order to relate the BTO thickness to its tetragonality.

\section{Experimental methods}
\label{sec:methods}

\subsection{Sample growth}

BTO/LSMO//Nb:STO heterostructures were fabricated by combining two physical vapor deposition techniques. LSMO electrodes were first grown by pulsed laser deposition (PLD) on TiO$_2$-terminated (001) Nb-doped (1\%) STO substrates at 700$^\circ$C under an oxygen partial pressure of $2.5\times10^{-1}$~mbar, using a Nd:YAG laser ($\lambda = 355$~nm, 15~ns pulses, 2.5~Hz repetition rate). The deposition time was adjusted to obtain a nominal LSMO thickness of 22~nm. BTO films were then grown by oxygen-assisted molecular beam epitaxy (OA-MBE). Prior to growth, the LSMO surface was cleaned by heating the substrate to 450$^\circ$C under an atomic oxygen plasma generated in a quartz cavity (oxygen partial pressure of $8.0\times10^{-1}$~mbar, radio-frequency power of 350~W). BTO was grown under the same conditions at a (Ba+Ti) deposition rate of about 0.06~nm/min, with deposition times adjusted to obtain nominal thicknesses of 5, 8 and 17~nm [Fig.~\ref{fig:rheed}(a)]. The samples are labeled by these nominal thicknesses; the values measured by x-ray reflectometry (XRR) are given in the supplementary material (Sec.~SI-01).

\subsection{Structural characterization}

The relaxation of BTO films was followed in situ by RHEED and ex situ by XRD, including reciprocal space mapping (RSM) and rocking curves (RC). RHEED images were recorded during growth with an electron beam ($E = 30$~keV) at grazing incidence ($\alpha < 3^\circ$) along the [100] direction. The in-plane lattice parameter evolution can be extracted from these RHEED patterns.\cite{Barbier2005} In each image, the streak spacing $S$ was obtained from pseudo-Voigt fits of the integrated-intensity streaks, after correction of the image rotation. Considering a pseudomorphic LSMO, i.e., $a_\mathrm{LSMO} = a_\mathrm{STO}$, the equivalent in-plane parameter of the growth front is $a = a_\mathrm{STO} S_0/S$, $S_0$ being the spacing on the first image after the start of growth. The thickness at each image was deduced from the growth time assuming a constant rate. XRD measurements were performed using a Rigaku SmartLab diffractometer equipped with a Cu K$\alpha_1$ source, a Ge(220)$\times$2 monochromator, and a HyPix-3000 detector operated in one-dimensional mode. RSMs were acquired around the STO (103) and (002) reflections with a step size of 0.02$^\circ$. The average BTO lattice parameters were extracted from a two-dimensional Gaussian fit to the (103) reflection. The diffuse (103) intensity was analyzed slice by slice by fitting Gaussian profiles along $Q_x$ in $Q_z$ slices of 0.01~\AA$^{-1}$. The coherent BTO thickness was determined from the Laue oscillations of the specular (002) rod [Fig.~S4(c) in the supplementary material] using a kinematic model of the BTO/LSMO//STO stack, including a coherently strained BTO block of $N$ unit cells with a uniform $c$-lattice parameter. Rocking curves of the BTO (002) reflection were acquired with a step size of 0.002$^\circ$ at the maximum intensity BTO peak position of each film and fitted using two Pearson VII functions. A detailed description of the procedures used to extract the lattice parameters and the coherent thickness is provided in the supplementary material (Sec.~SI-02).

\section{Results}
\label{sec:results}

\begin{figure}[tb]
\includegraphics[width=\linewidth]{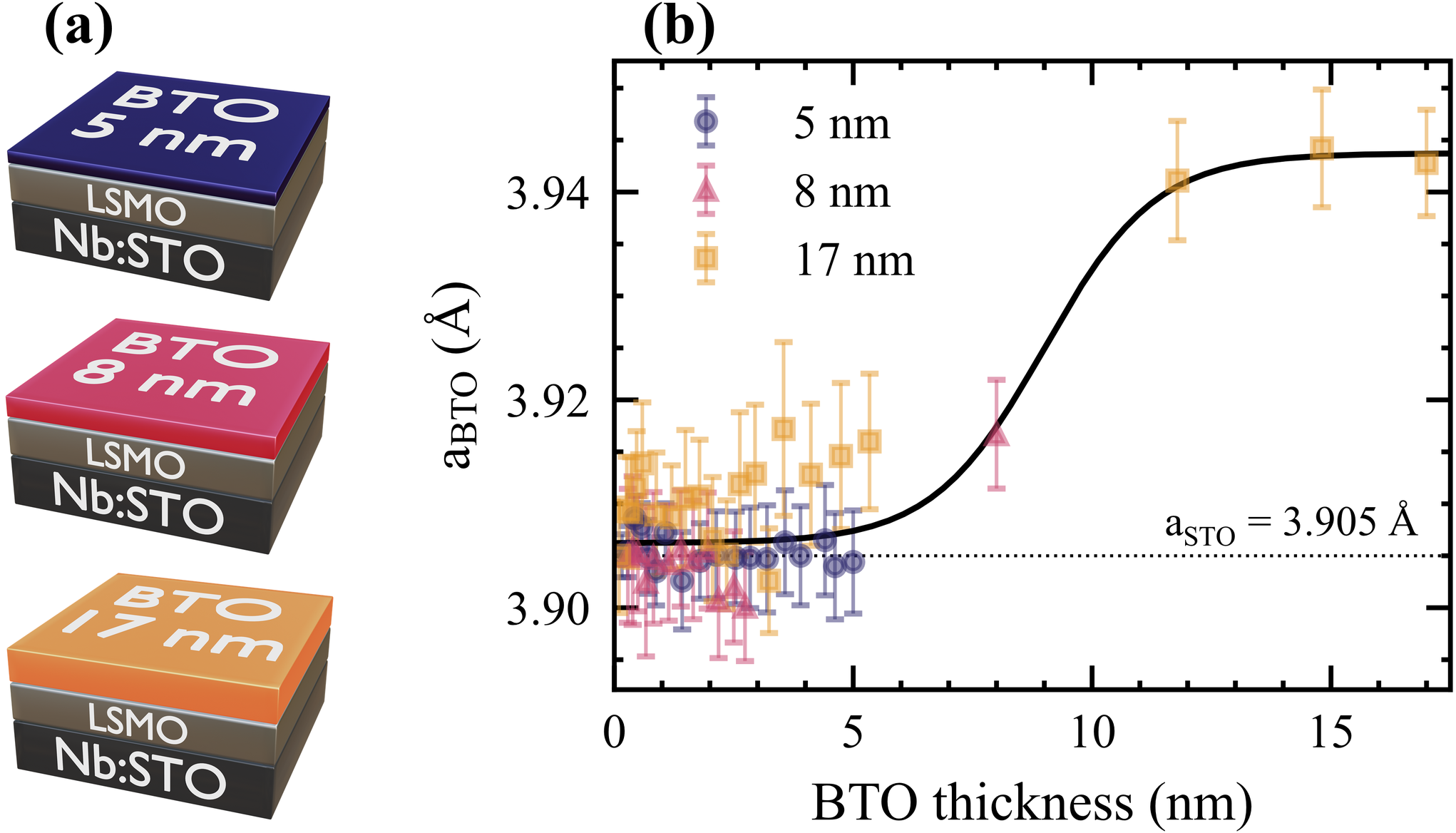}
\caption{Samples and in situ relaxation of the BTO growth front. (a) Schematic of the BTO/LSMO/Nb:STO(001) heterostructures. (b) In-plane parameter of the growth front measured by RHEED as a function of the BTO thickness. Solid line: logistic fit.}
\label{fig:rheed}
\end{figure}

The in-plane lattice parameter $a$ extracted from the RHEED remains close to $a_\mathrm{STO}$ up to about 5~nm, indicating a coherently strained BTO growth front, before progressively increasing with thickness as the film relaxes [Fig.~\ref{fig:rheed}(b)]. The 5~nm film therefore appears to remain coherent throughout its thickness. At the end of growth, it reaches 3.917~\AA\ for the 8~nm film and 3.943~\AA\ for the 17~nm film, corresponding to about 42\% of the relaxation toward bulk BTO. A logistic fit, used as a phenomenological description, places the transition between about 6 and 12~nm (10--90\% of the change), centered at $9.0 \pm 1.0$~nm.

\begin{figure}[tb]
\includegraphics[width=\linewidth]{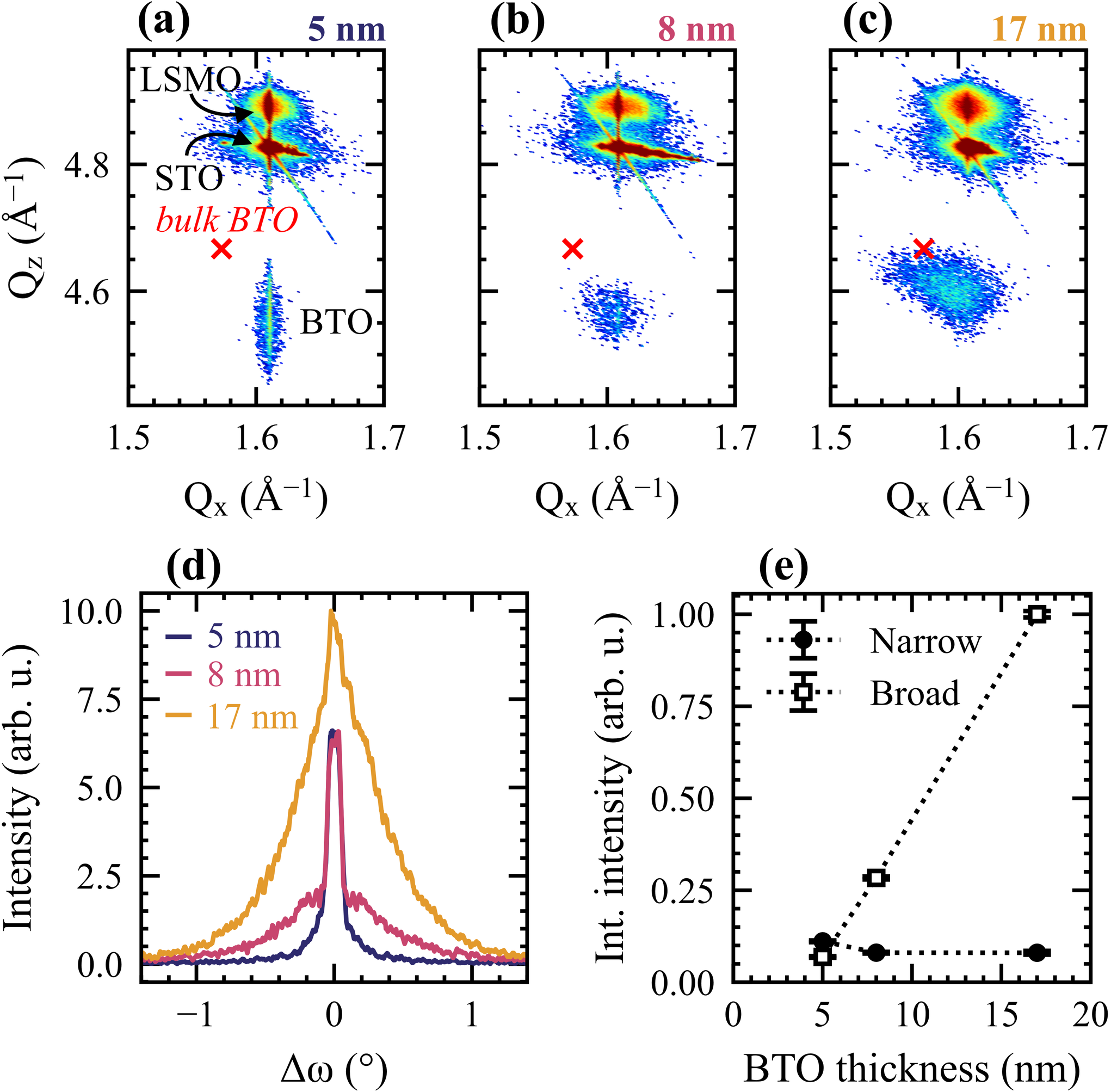}
\caption{Reciprocal space maps and rocking curves of the BTO films. (a)--(c) (103) RSMs of the 5, 8 and 17~nm films (logarithmic scale). Red cross: bulk tetragonal BTO. (d) BTO (002) rocking curves on a common intensity scale versus $\Delta\omega$ from the narrow-component center. (e) Integrated intensities of the narrow and broad components (Table~\ref{tab:RC}), normalized to the broad component of the 17~nm film. Dotted lines are guides to the eye.}
\label{fig:xrd}
\end{figure}

The (103) RSMs [Figs.~\ref{fig:xrd}(a)--\ref{fig:xrd}(c)] show a pseudomorphic LSMO electrode in the three samples ($a = 3.903$--3.906~\AA, $c = 3.855$~\AA), as expected for LSMO on STO.\cite{Maurice2003} The BTO peak of the 5~nm film lies on the substrate crystal truncation rod (CTR), with $a = 3.906 \pm 0.002$~\AA\ and $c = 4.140 \pm 0.005$~\AA, close to the values reported for fully strained BTO on SrRuO$_3$/STO (4.143~\AA\ predicted, up to 4.166~\AA\ measured).\cite{Petraru2007} For the 8 and 17~nm films, the peak broadens along $Q_x$ and shifts toward the BTO bulk position, to $a = 3.916$~\AA\ and 3.939~\AA, i.e., relaxation degrees $R = (a - a_\mathrm{STO})/(a_\mathrm{bulk} - a_\mathrm{STO})$ of 12 and 38\%. In the 17~nm film, the intensity extends continuously from the substrate CTR to the vicinity of the bulk position [Fig.~\ref{fig:xrd}(c)], indicating a continuous distribution of strain states rather than a single relaxed lattice. No reflection associated with $a$-oriented domains was detected.

The rocking curves of the BTO (002) reflection [Fig.~\ref{fig:xrd}(d), Table~\ref{tab:RC}] contain two components, which are also visible in the (002) RSMs shown in the supplementary material (Sec.~SI-03). A narrow component, 0.08--0.10$^\circ$ wide, arises from regions coherent with the substrate over long distances, whereas a broad component arises from diffuse scattering by distorted regions. This line shape is characteristic of layers containing misfit dislocations at low density.\cite{Kaganer1997} In the 5~nm film, the broad component is weak (0.35$^\circ$ wide) and has the lattice parameters of the coherent part within 0.01~\AA, which points to a small orientational disorder without relaxation. For the 8 and 17~nm films, it widens to 0.77 and 0.75$^\circ$ and dominates, the narrow fraction falling from 0.62 (5~nm) to 0.22 and 0.07. The integrated intensity of the broad component increases by a factor of about 15 from 5 to 17~nm, whereas that of the narrow component decreases from 33 to 24~cps\,deg between 5 and 8~nm and then remains constant [Fig.~\ref{fig:xrd}(e)]. The BTO added beyond about 8~nm therefore does not contribute to the coherent scattering.

\begin{table}[tb]
\caption{\label{tab:RC}Two-component Pearson VII fits of the BTO (002) rocking curves: full width at half maximum (FWHM) and integrated intensity $I$ of the narrow ($n$) and broad ($b$) components, and narrow fraction $f_n = I_n/(I_n + I_b)$. Values in parentheses: statistical uncertainties on the last digits.}
\begin{ruledtabular}
\begin{tabular}{lccccc}
 & \multicolumn{2}{c}{Narrow component} & \multicolumn{2}{c}{Broad component} & \\
\cline{2-3}\cline{4-5}
Film & \hd{FWHM}{($^\circ$)} & \hd{$I_n$}{(cps\,deg)} & \hd{FWHM}{($^\circ$)} & \hd{$I_b$}{(cps\,deg)} & $f_n$ \\
\hline
5~nm & 0.097(2) & 33.2(7) & 0.353(8) & 20.5(6) & 0.62(1) \\
8~nm & 0.083(2) & 24.0(7) & 0.773(15) & 84.6(13) & 0.221(5) \\
17~nm & 0.100(12) & 23.9(15) & 0.749(8) & 298.4(26) & 0.074(4) \\
\end{tabular}
\end{ruledtabular}
\end{table}

\begin{figure}[tb]
\includegraphics[width=\linewidth]{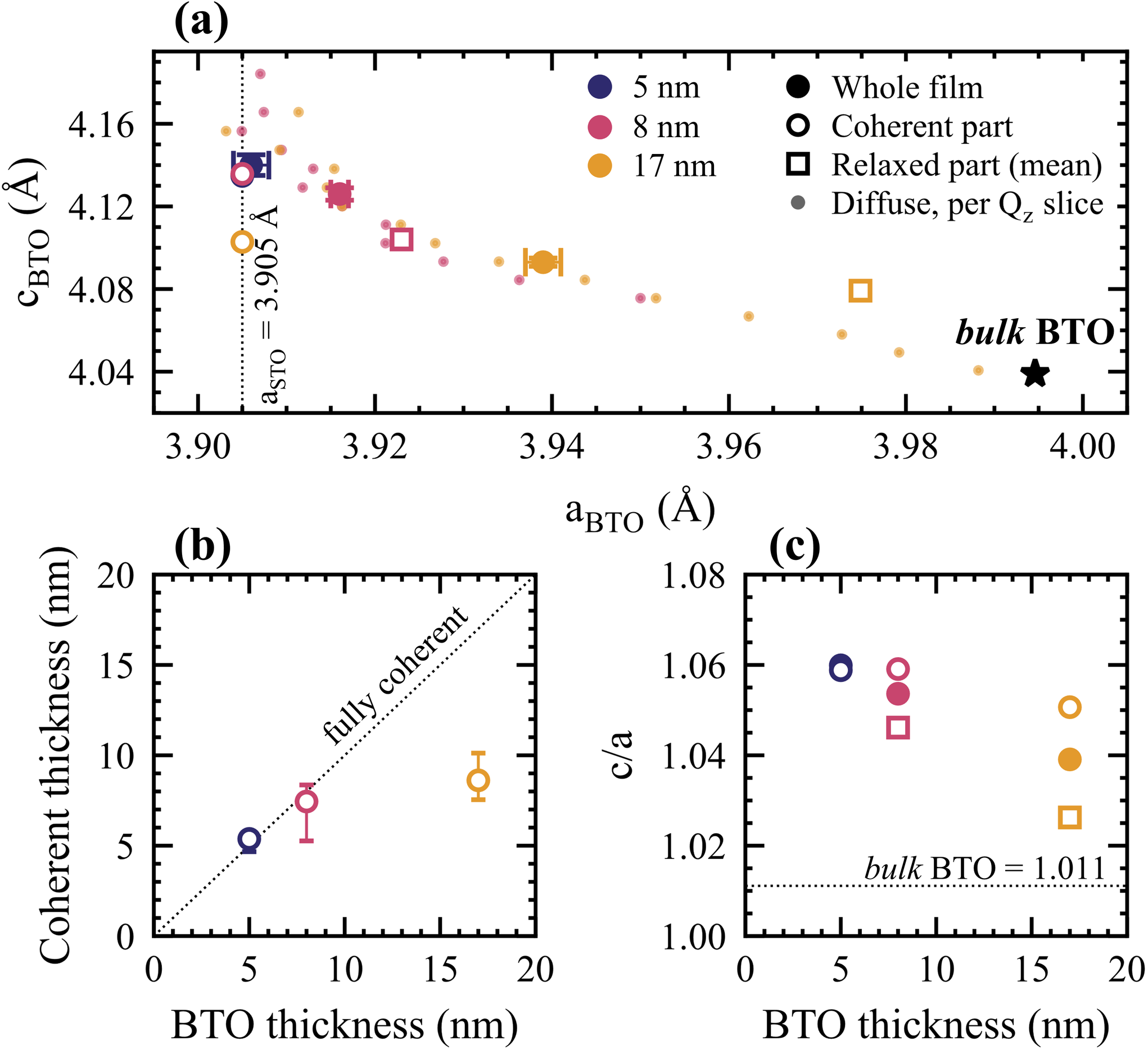}
\caption{Lattice parameters, coherent thickness and tetragonality of the BTO films. (a) $c$ versus $a$ of BTO: whole film (filled circles, single-peak fit of the (103) maps), coherent part (open circles, $a = a_\mathrm{STO}$, $c$ from the kinematic model), mean of the relaxed part (open squares, two-Gaussian fit of the diffuse (103) intensity) and center of the diffuse intensity of each $Q_z$ slice (dots, 8 and 17~nm films). Star: bulk BTO. (b) Coherent thickness versus BTO thickness (kinematic fits in Fig.~S4(c) of the supplementary material). (c) $c/a$ versus BTO thickness.}
\label{fig:lattice}
\end{figure}

The diffuse (103) intensity reveals how the strain state evolves across the relaxed films. In the $(a,c)$ plane [Fig.~\ref{fig:lattice}(a)], the centers of successive $Q_z$ slices follow a continuous path for both the 8 and 17~nm films, extending from the coherent state ($a \approx 3.905$~\AA, $c \approx 4.15$~\AA) toward the bulk BTO position ($a = 3.988$~\AA, $c = 4.041$~\AA). The whole-film averages and the lattice parameters assigned to the relaxed components lie within 0.025~\AA\ of this path in $c$. Its mean slope, $dc/da \approx -1.2$ to $-1.5$, corresponds to $2C_{13}/C_{33} \approx 1.2$--1.5 for a biaxially strained tetragonal cell, yielding an effective Poisson ratio $\nu = 0.38$--0.43, within the range inferred from reported elastic constants of BTO (about 0.96--1.84 for $2C_{13}/C_{33}$).\cite{Pertsev1998,Berlincourt1958} This trend indicates that the out-of-plane lattice parameter follows the local in-plane parameter through the elastic response of BTO. The relaxed component reaches $a = 3.923$~\AA\ ($R = 20\%$) in the 8~nm film and $a = 3.975$~\AA\ ($R = 78\%$) in the 17~nm film. All extracted $a$- and $c$-lattice parameters are reported in Table~\ref{tab:lattice}.

\begin{table*}[tb]
\caption{\label{tab:lattice}Lattice parameters, tetragonality and relaxation degree $R$ of the BTO films. The in-plane parameter of the coherent part is fixed to $a_\mathrm{STO} = 3.905$~\AA. $t_\mathrm{coh}$: coherent thickness, with the uncertainty range in parentheses. Other values in parentheses: uncertainties on the last digits.}
\begin{ruledtabular}
\begin{tabular}{lccccccccccc}
 & \multicolumn{4}{c}{Whole film} & \multicolumn{3}{c}{Coherent part} & \multicolumn{4}{c}{Relaxed part} \\
\cline{2-5}\cline{6-8}\cline{9-12}
Film & $a$ (\AA) & $c$ (\AA) & $c/a$ & $R$ (\%) & $c$ (\AA) & $c/a$ & $t_\mathrm{coh}$ (nm) & $a$ (\AA) & $c$ (\AA) & $c/a$ & $R$ (\%) \\
\hline
5~nm & 3.906(2) & 4.140(5) & 1.060(1) & 1(2) & 4.135 & 1.059 & 5.4 (4.7--5.7) & -- & -- & -- & -- \\
8~nm & 3.916(1) & 4.126(3) & 1.054(1) & 12(1) & 4.136 & 1.059 & 7.4 (5.3--8.4) & 3.923 & 4.104 & 1.046 & 20 \\
17~nm & 3.939(2) & 4.093(2) & 1.039(1) & 38(2) & 4.103 & 1.051 & 8.6 (7.5--10.1) & 3.975 & 4.079 & 1.026 & 78 \\
\end{tabular}
\end{ruledtabular}
\end{table*}

The coherent thickness, extracted from the specular (002) rod [Fig.~S4(c)], is 5.4~nm for the 5~nm film and 7.4~nm for the 8~nm film, within the corresponding film thicknesses and fit uncertainties. It reaches only 8.6~nm for the 17~nm film [Fig.~\ref{fig:lattice}(b)]. In the 8~nm film, the coherent thickness therefore spans almost the entire film, even though the broad rocking-curve component accounts for 78\% of the integrated intensity. This coexistence is consistent with a laterally inhomogeneous onset of relaxation, with coherent regions alongside regions distorted by dislocations. In the 17~nm film, the coherent thickness saturates at about 9~nm, consistent with the nearly constant narrow-component intensity and with the thickness range over which the growth front relaxes.

\section{Discussion}
\label{sec:discussion}

The persistence of coherence up to about 5~nm is notable because this thickness exceeds the equilibrium critical thickness estimated from the Matthews--Blakeslee force-balance model\cite{Matthews1974}:
\begin{equation}
h_\mathrm{c} \cong (b/f)\left[4\pi(1+\nu)\right]^{-1}\left[\ln(h_\mathrm{c}/b)+1\right],
\label{eq:hc}
\end{equation}
where $b$ is the Burgers vector, $f$ the misfit and $\nu$ the Poisson ratio. Taking $b = a_\mathrm{bulk}$ for $a\langle100\rangle$ dislocations and $f = 0.023$, Eq.~(\ref{eq:hc}) gives $h_\mathrm{c} = 3.5$~nm for $\nu = 0.30$ and 3.1--3.2~nm for the effective $\nu = 0.38$--0.43 inferred above. These estimates depend on the assumed dislocation geometry and associated prefactor, as described in the supplementary material (Sec.~SI-04). The 5~nm film thus remains coherent beyond the predicted equilibrium threshold, consistent with metastable coherence in strained-layer epitaxy, where dislocation nucleation and glide can be kinetically delayed.\cite{Dodson1987} This interpretation is compatible with the present data: in the 17~nm sample, the in-plane parameter of the growth front remains within about 0.01~\AA\ of $a_\mathrm{STO}$ up to 5.3~nm, while the 8 and 17~nm films, respectively about two and five times thicker than the estimated critical thickness, are only 12\% and 38\% relaxed on average. Such incomplete relaxation is consistent with the dislocation half-loops reported in as-grown BTO films.\cite{Suzuki1999} The predicted critical thickness is also close to the 2--4~nm range in which misfit dislocations were detected by electron microscopy in MBE-grown BTO on STO.\cite{Sun2004} Isolated dislocations below the sensitivity of XRD therefore cannot be excluded in the 5~nm film.

Above 5~nm, the RHEED and XRD results together show how growth-front relaxation develops into a distribution of strain states in the film. Measurable relaxation appears between 5 and 8~nm, while the coherent peak remains at the substrate position and the film-averaged lattice parameter shifts toward the bulk value, as expected for a low density of misfit dislocations.\cite{Kaganer1997} Beyond about 9~nm, the coherent thickness no longer increases appreciably, and additional BTO contributes predominantly to diffuse scattering. The local relaxation degree reaches about 90\% in the most relaxed regions. At the end of growth, the RHEED-derived in-plane parameters of 3.917 and 3.943~\AA\ for the 8 and 17~nm films are close to the ex situ film averages of 3.916 and 3.939~\AA, respectively, but below the $a = 3.975$~\AA\ value of the relaxed component in the 17~nm film. The most relaxed regions may therefore coexist laterally with less relaxed regions up to the surface, or undergo further relaxation during cooling; the present measurements cannot distinguish these scenarios.

Figure~\ref{fig:lattice}(c) summarizes the resulting thickness dependence of BTO tetragonality and its implications for device design. Up to about 5~nm, BTO remains coherent, with $c/a = 1.060$, approximately 5\% above the bulk value of 1.011. This range encompasses the barrier thicknesses used in ferroelectric tunnel junctions and memristors (1--3~nm).\cite{Garcia2009,Chanthbouala2012} The associated compressive strain is also expected to enhance the out-of-plane polarization,\cite{Pertsev1998,Choi2004,Lichtensteiger2005} without the local polarization suppression associated with dislocation strain fields.\cite{Chu2004,Nagarajan2005} The lower thickness limit for ferroelectricity is predicted to be about six unit cells for BTO between SrRuO$_3$ electrodes.\cite{Junquera2003} Although films thinner than the critical thickness are stable against misfit-dislocation formation, films between that threshold and 5~nm remain metastable and may relax under a post-growth thermal budget. Between about 5 and 9~nm, the average tetragonality remains high ($c/a = 1.054$ at 8~nm and 1.059 for its coherent component), but diffuse scattering indicates that dislocation-related distortions become substantial. The associated strain gradients can suppress polarization locally or generate flexoelectric fields,\cite{Nagarajan2005,Catalan2005,Lee2011} which may be relevant when a spatially homogeneous polarization is required. Beyond about 10~nm, a coherent region of roughly 9~nm coexists with partially relaxed material whose tetragonality approaches the bulk value, reaching $c/a = 1.026$ in the relaxed component of the 17~nm film (film average: 1.039). The reduced tetragonality decreases the structural distinction between out-of-plane and in-plane polarization states and may favor polarization rotation,\cite{Fu2000} consistent with reports of in-plane polarization components in relaxed upper regions of BTO films.\cite{Herklotz2025} Such components are relevant to electro-optic devices exploiting the large Pockels coefficient of BTO,\cite{Abel2019} while the strain gradient between coherent and relaxed regions provides an additional flexoelectric degree of freedom.\cite{Catalan2005,Lee2011,Damodaran2016}

\section{Conclusion}
\label{sec:conclusion}

In summary, BTO films grown by MBE on LSMO/Nb:STO(001) remain coherent up to about 5~nm, beyond the equilibrium critical thickness of about 3.5~nm, with $c/a = 1.060$. They then relax gradually and inhomogeneously: a coherent part, most likely adjacent to the electrode, saturates at about 9~nm, while the added material spans a continuum of strain states along the elastic line of BTO. Combining in situ RHEED with ex situ XRD thus links the relaxation of the growth front to the distribution of strain states in the films. The BTO thickness can be chosen accordingly to obtain either coherent and highly tetragonal BTO for tunnel junctions and interfacial magnetoelectric devices, or partially relaxed BTO with a reduced tetragonality for functions relying on polarization rotation, such as electro-optic modulation.

\section*{Supplementary Material}

See the supplementary material for the x-ray reflectivity measurements and fits (Sec.~SI-01), the extraction of the lattice parameters and of the coherent thickness from the reciprocal space maps (Sec.~SI-02), the symmetric (002) reciprocal space maps (Sec.~SI-03), and the calculation of the equilibrium critical thickness (Sec.~SI-04).

\begin{acknowledgments}
This work is supported by the France 2030 government investment plan managed by the “Agence Nationale de la Recherche (ANR)” through the project PEPR-SPIN SPINMAT (Grant ANR-22-EXSP-0007). The authors acknowledge again the “Agence Nationale de la Recherche (ANR)” for funding through the POLARYS project (Grant ANR-23-CE42-0011) and the IOBTO project (Grant ANR-15-CE09-0005-01). This work was also supported in part by C’Nano IdF, MAEBA grants.
\end{acknowledgments}

\section*{Author Declarations}

\subsection*{Conflict of Interest}

The authors have no conflicts to disclose.

\subsection*{Author Contributions}

\textbf{Edgar Chaslin}: Data curation, Formal analysis, Investigation, Methodology, Writing -- original draft.

\textbf{Jean-Baptiste Moussy}: Conceptualization, Funding acquisition, Project administration, Resources, Supervision, Writing -- review \& editing.

\textbf{Anne Forget}: Methodology, Writing -- review \& editing.

\textbf{Antoine Barbier}: Conceptualization, Funding acquisition, Project administration, Resources, Supervision, Writing -- review \& editing.

\section*{Data Availability}

The data that support the findings of this study are available from the corresponding author upon reasonable request.

\bibliography{refs}

\end{document}


\title{Supplementary Material: From coherent to partially relaxed BaTiO$_3$ on La$_{0.7}$Sr$_{0.3}$MnO$_3$ electrodes: a thickness guide to tetragonality}

\author{Edgar Chaslin}
\email{edgar.chaslin@cea.fr}
\author{Jean-Baptiste Moussy}
\author{Anne Forget}
\author{Antoine Barbier}
\email{antoine.barbier@cea.fr}
\affiliation{Université Paris-Saclay, CEA, CNRS, Service de Physique de l'Etat Condensé (SPEC), 91191 Gif-sur-Yvette, France}

\maketitle
\thispagestyle{plain}

\section{X-ray reflectivity (XRR)}
\label{si:01}

XRR curves were recorded on the Rigaku SmartLab diffractometer used for the XRD measurements (Cu~K$\alpha_1$, $\lambda = 1.5406$~\AA, parallel beam, Ge(220)$\times$2 monochromator), in a continuous $2\theta/\omega$ scan from 0 to $3^\circ$ with a step of $0.002^\circ$ and a speed of $0.4^\circ$/min. The curves were fitted with the XRR module of SmartLab Studio II, using a LSMO//STO or BTO/LSMO//STO stack. The thickness, roughness and density of the LSMO and BTO layers, the roughness of the STO surface, the intensity scale, a constant background, and the sample size and curvature entering the footprint correction were refined. The density of STO was fixed to 5.117~g\,cm$^{-3}$.

\begin{figure}[h]
\includegraphics[width=\linewidth]{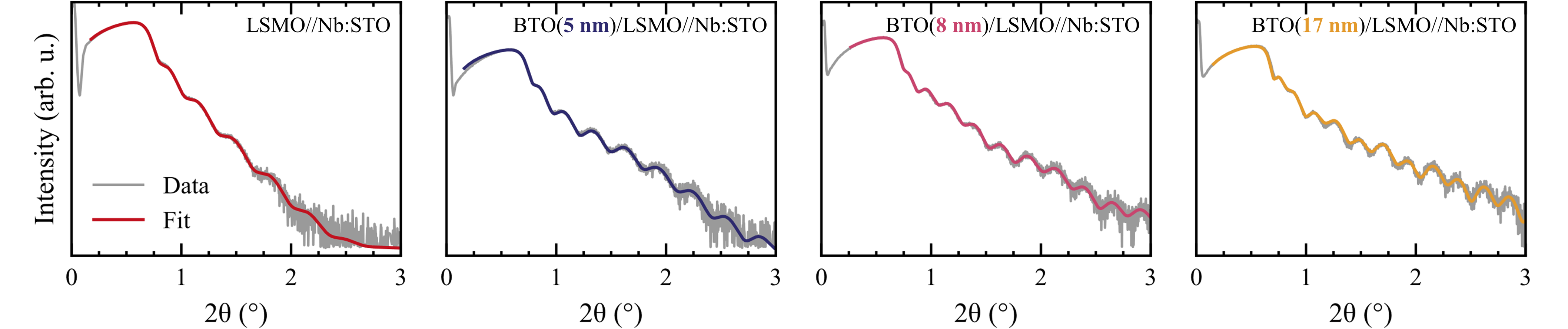}
\caption{\label{fig:XRR}X-ray reflectivity of the LSMO//Nb:STO template and of the 5, 8 and 17~nm BTO/LSMO//Nb:STO films.}
\end{figure}

Figure~\ref{fig:XRR} shows the measured and fitted curves and Table~\ref{tab:XRR} the fitted parameters. The BTO thicknesses are 5.04, 8.87 and 16.63~nm, within 0.9~nm of the nominal values (5, 8 and 17~nm), and the LSMO thicknesses range from 20.0 to 23.9~nm. The fitted BTO density decreases with the thickness (6.34, 6.01 and 5.51~g\,cm$^{-3}$, for a bulk value of 6.02~g\,cm$^{-3}$). The decrease may reflect a lower effective density of the thicker films, for instance through structural defects such as misfit dislocations and the associated lattice relaxation, through a gradient of the electron density or roughness not described by the single-layer model, or through correlations between density, roughness and thickness in the fit.

\begin{table}[t]
\caption{\label{tab:XRR}Parameters of the XRR fits: thickness $t$, roughness $\sigma$ and density $\rho$ of each layer. Values in parentheses: estimated errors given by the fitting software (last digits).}
\begin{ruledtabular}
\begin{tabular}{llccc}
Sample & Layer & $t$ (nm) & $\sigma$ (nm) & $\rho$ (g\,cm$^{-3}$) \\
\hline
LSMO//Nb:STO & LSMO & 23.63(6) & 1.390(6) & 6.394(18) \\
 & STO & -- & 1.45(4) & 5.117 (fixed) \\
\hline
BTO(5 nm)/LSMO//Nb:STO & BTO & 5.04(13) & 0.875(17) & 6.34(4) \\
 & LSMO & 21.93(15) & 0.10(4) & 6.61(4) \\
 & STO & -- & 0.96(3) & 5.117 (fixed) \\
\hline
BTO(8 nm)/LSMO//Nb:STO & BTO & 8.87(4) & 0.704(7) & 6.01(3) \\
 & LSMO & 23.88(5) & 0.46(3) & 6.44(4) \\
 & STO & -- & 0.76(3) & 5.117 (fixed) \\
\hline
BTO(17 nm)/LSMO//Nb:STO & BTO & 16.63(5) & 0.679(6) & 5.511(8) \\
 & LSMO & 20.04(5) & 0.81(9) & 6.13(2) \\
 & STO & -- & 0.390(5) & 5.117 (fixed) \\
\end{tabular}
\end{ruledtabular}
\end{table}

\section{Reciprocal space maps}
\label{si:02}

\subsection*{Whole-film parameters}

\begin{figure}[h]
\includegraphics[width=\linewidth]{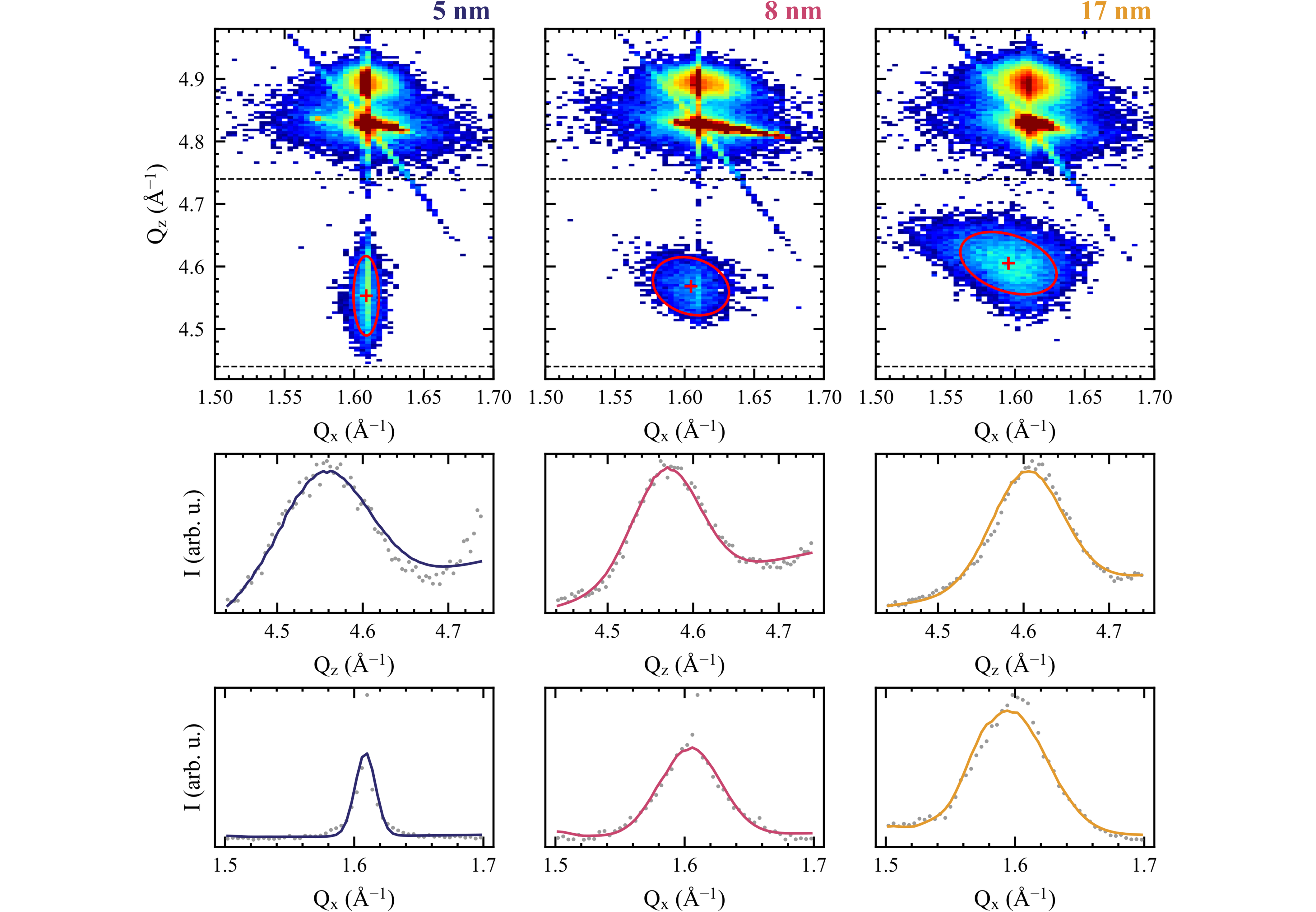}
\caption{\label{fig:RSMwhole}Whole-film parameters. Top panels: RSMs of the 5, 8 and 17~nm films (logarithmic scale), fit window (dashed), half-maximum contour (red) and center ($+$) of the fitted two-dimensional Gaussian. Middle panels: Mean intensity of the fit window versus $Q_z$. Bottom panels: Mean intensity of the fit window versus $Q_x$. Gray dots: data. Solid line: fitted model.}
\end{figure}

The BTO signal in each (103) RSM was fitted with a single rotated two-dimensional Gaussian and a linear background [Fig.~\ref{fig:RSMwhole}]. The fit was performed on the raw data over a window containing the full BTO signal while avoiding the STO peak. The resulting lattice parameters are $a/c = 3.906/4.140$, $3.916/4.126$, and $3.939/4.093$~\AA\ for the 5, 8, and 17~nm films, respectively. Tests using alternative peak functions, intensity centroids and fit windows were used to estimate the uncertainties reported in Table~II of the main text. The fitted Gaussian is tilted by 0.1$^\circ$, 10.2$^\circ$, and 21.5$^\circ$ for the 5, 8, and 17~nm films, respectively, reflecting the increasing correlation between $a$ and $c$.

\subsection*{Quasi-coherent and relaxed parts of the diffuse intensity}

\begin{figure}[h]
\includegraphics[width=\linewidth]{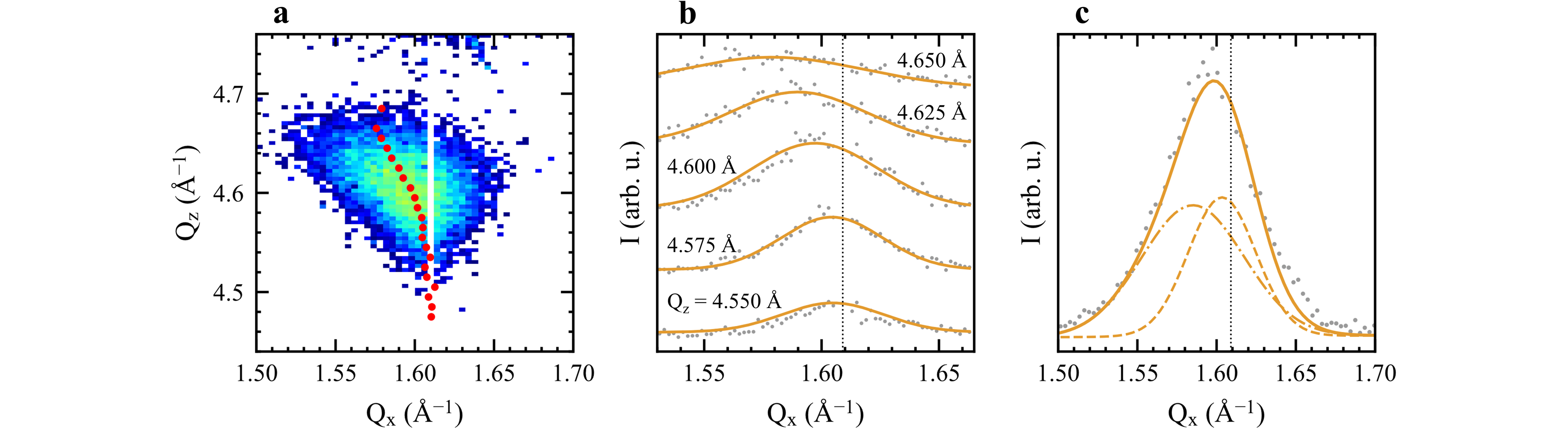}
\caption{\label{fig:RSMdiffuse}Diffuse (103) intensity. (a) Map of the 17~nm film with the substrate CTR and the instrumental streaks masked. Red dots: centers of the Gaussian fitted in each $Q_z$ slice. (b) $|Q_x|$ profiles of five slices of the 17~nm film. Solid line: Gaussian fits. Dotted line: substrate rod. (c) $|Q_x|$ profile of the 17~nm film averaged over $Q_z = 4.58$--4.64~\AA$^{-1}$. Dashed lines: two Gaussian components. Solid line: sum of the two components.}
\end{figure}

To separate the strain states, the substrate crystal truncation rod (CTR) was masked in the (103) RSMs [Fig.~\ref{fig:RSMdiffuse}(a)]. First, the diffuse intensity was analyzed using Gaussian fits to $Q_x$ profiles in successive $Q_z$ slices of 0.01~\AA$^{-1}$ [Fig.~\ref{fig:RSMdiffuse}(b)]. Only fits with a signal-to-uncertainty ratio above 5 and a center uncertainty below 0.005~\AA$^{-1}$ were retained, yielding 15 and 21 slices for the 8 and 17~nm films, respectively. Second, the full diffuse signal was fitted with one or two rotated two-dimensional Gaussians. The components correspond to quasi-coherent and relaxed contributions, with approximately equal fitted intensities in both films [Fig.~\ref{fig:RSMdiffuse}(c)]. However, because the slice centers form a continuous trajectory, these components represent regions of a continuous strain distribution rather than distinct layers; their intensity fractions were therefore not interpreted as volume fractions. The 5~nm film was not decomposed, as its diffuse signal exhibits lattice parameters consistent with the quasi-coherent component.

\subsection*{Coherent thickness}

\begin{figure}[h]
\includegraphics[width=\linewidth]{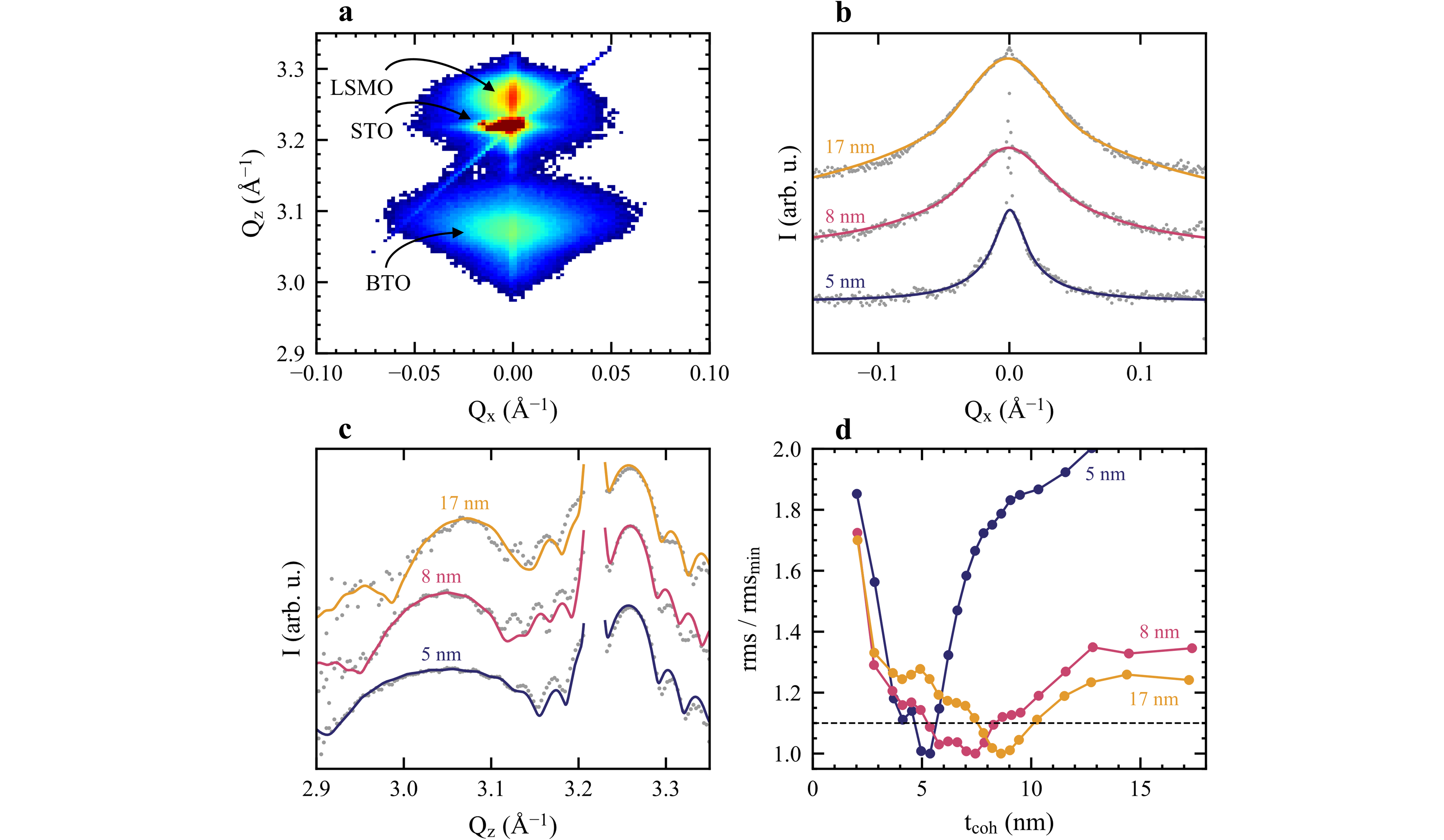}
\caption{\label{fig:RSMcoh}Coherent thickness. (a) (002) RSM of the 17~nm film (logarithmic scale). (b) $Q_x$ profiles at the BTO maximum ($\pm0.02$~\AA$^{-1}$ in $Q_z$) of the 5, 8 and 17~nm films. Gray dots: data. Solid lines: fitted broad component. (c) Integrated narrow component versus $Q_z$. Gray dots: data. Solid lines: kinematic model at the minimum of the residuals. (d) Residual, normalized to its minimum, versus the imposed coherent thickness $Nc$. Dashed line: limit of 10\% above the minimum used to estimate the uncertainties.}
\end{figure}

The coherent thickness was determined from the specular (002) rod, corresponding to the scattering coherent with the STO substrate [Fig.~\ref{fig:RSMcoh}(a)]. The narrow component was separated from the broad diffuse contribution by fitting the latter away from the substrate CTR and integrating the remaining intensity along $Q_x$ [Fig.~\ref{fig:RSMcoh}(b)]. The resulting $Q_z$ profiles were fitted using a kinematic model of the STO/LSMO/BTO stack, with a coherently strained BTO block of $N$ unit cells and a uniform $c$-lattice parameter [Fig.~\ref{fig:RSMcoh}(c)]. The model includes the finite experimental $Q_z$ resolution and was fitted for fixed values of $N$ to determine the best agreement with the measured Laue oscillations. The resulting coherent thicknesses are $t_\mathrm{coh}=5.4$, 7.4, and 8.6~nm for the 5, 8, and 17~nm films, respectively, corresponding to $N=13$, 18, and 21~unit cells. The fitted BTO $c$ parameters are 4.135, 4.136, and 4.103~\AA, respectively. The uncertainty ranges obtained from the residual variation are 4.7--5.7, 5.3--8.4, and 7.5--10.1~nm [Fig.~\ref{fig:RSMcoh}(d)].

\section{Symmetric (002) reciprocal space maps}
\label{si:03}

\begin{figure}[h]
\includegraphics[width=\linewidth]{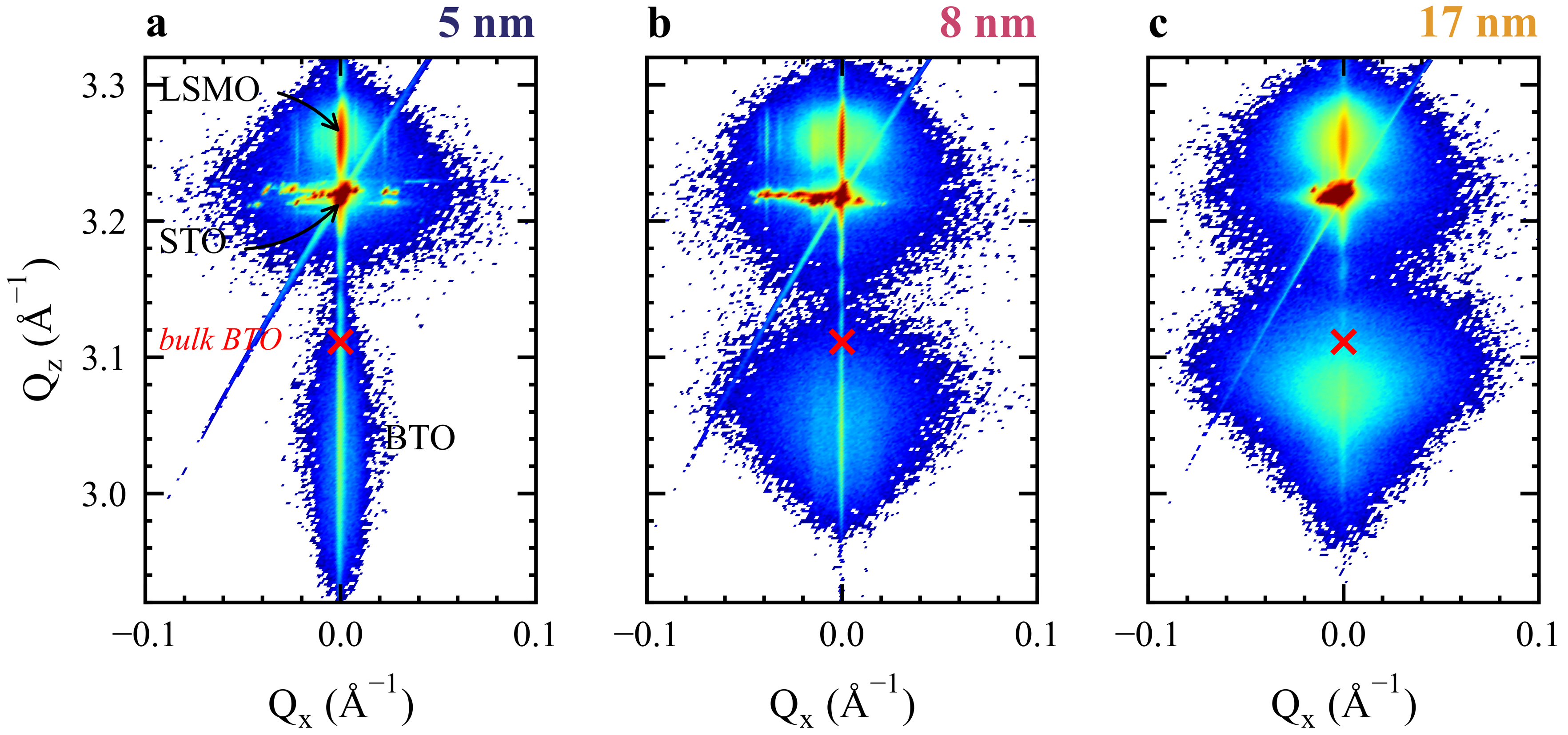}
\caption{\label{fig:RSM002}(002) RSMs of the (a) 5, (b) 8 and (c) 17~nm films (logarithmic scale, same intensity range). Red cross: bulk tetragonal BTO. The oblique line through the STO peak is an instrumental streak.}
\end{figure}

Figure~\ref{fig:RSM002} shows the RSMs recorded around the STO (002) reflection for the 5, 8 and 17~nm films, on the same logarithmic intensity scale. In the 5~nm film, the BTO intensity is concentrated along the specular rod, with a weak diffuse contribution. In the 8 and 17~nm films, a narrow component along the CTR coexists with a broad component extending along $Q_x$, whose intensity increases with the film thickness. A rocking curve recorded at the BTO peak position is a cut of these maps approximately along $Q_x$, so that these two components correspond to the narrow and broad components of the BTO (002) rocking curves [Fig.~2(d) and Table~I of the main text]. The narrow component was used to determine the coherent thickness (Sec.~SI-02).

\section{Equilibrium critical thickness}
\label{si:04}

The equilibrium critical thickness $h_\mathrm{c}$ of BTO on LSMO/STO was estimated from the force balance of Matthews and Blakeslee\cite{Matthews1974}:
\begin{equation}
h_\mathrm{c} = \frac{b}{f}\,\frac{1}{4\pi(1+\nu)}\left[\ln\left(\frac{h_\mathrm{c}}{b}\right)+1\right],
\label{eq:hcSI}
\end{equation}
where $b$ is the Burgers vector, $f$ the misfit and $\nu$ the Poisson ratio. Equation~(\ref{eq:hcSI}) was solved by fixed-point iteration starting from $h_\mathrm{c} = 1$~nm, which converges to $10^{-9}$~\AA\ in 23 iterations. The calculation uses $f = 0.023$, the misfit between STO ($a_\mathrm{STO} = 3.905$~\AA) and bulk BTO ($a_\mathrm{bulk} = 3.9946$~\AA), and a Burgers vector $b = 3.9946$~\AA\ ($a\langle100\rangle$ dislocation, $b = a_\mathrm{bulk}$).

\subsection*{Sensitivity to $b$ and $\nu$}
Table~\ref{tab:hc} gives $h_\mathrm{c}$ for $\nu = 0.30$ and for the effective values $\nu = 0.38$ and 0.43 deduced from the slope of the $(a,c)$ path, and for a Burgers vector equal to $a_\mathrm{bulk}$ or to $a_\mathrm{STO}$. The result lies between 3.0 and 3.5~nm.

\begin{table}[h]
\caption{\label{tab:hc}Equilibrium critical thickness $h_\mathrm{c}$ (nm) from Eq.~(\ref{eq:hcSI}) for $f = 0.022$.}
\begin{ruledtabular}
\begin{tabular}{lccc}
 & $\nu = 0.30$ & $\nu = 0.38$ & $\nu = 0.43$ \\
\hline
$b = 3.9946$~\AA\ ($a_\mathrm{bulk}$) & 3.53 & 3.24 & 3.07 \\
$b = 3.905$~\AA\ ($a_\mathrm{STO}$) & 3.46 & 3.17 & 3.00 \\
\end{tabular}
\end{ruledtabular}
\end{table}

\subsection*{Dependence on the dislocation geometry}
The prefactor $1/[4\pi(1+\nu)]$ depends on the dislocation geometry assumed, the literature using $1/[2\pi(1+\nu)]$, $1/[4\pi(1+\nu)]$ or $1/[8\pi(1+\nu)]$. Replacing $4\pi$ by $2\pi$ or $8\pi$ in Eq.~(\ref{eq:hcSI}) gives $h_\mathrm{c} = 9.2$~nm and 1.1~nm for $b = a_\mathrm{bulk}$ and $\nu = 0.30$, and 7.9--9.2~nm and 0.9--1.1~nm over the whole range of Table~\ref{tab:hc}. The value of $h_\mathrm{c}$ is therefore known to within a factor of about 4 depending on this choice, and the 3.5~nm quoted in the text corresponds to the $4\pi$ form only.

\bibliography{refs}